\documentclass[twocolumn,10pt]{article}

\usepackage[utf8]{inputenc}
\usepackage[T1]{fontenc}
\usepackage{amsmath,amssymb,amsthm}
\usepackage{booktabs}
\usepackage{graphicx}
\usepackage[margin=0.75in,columnsep=0.22in]{geometry}
\usepackage[numbers,sort&compress]{natbib}
\usepackage{url}
\usepackage[colorlinks=true,linkcolor=blue,citecolor=blue,urlcolor=blue]{hyperref}
\usepackage{microtype}
\usepackage{placeins}
\usepackage{array}
\usepackage{listings}
\newcommand{\ql}{QuantLib}
\newcommand{\pr}[1]{PR~\##1}
\newcommand{\ArtifactURL}{\url{https://github.com/runchee/quant-defect-census}}
\newcommand{\ArtifactDOI}{\href{https://doi.org/10.5281/zenodo.24670850}{10.5281/zenodo.24670850}}
\newcommand{\artifact}[1]{artifact file \texttt{#1}}

\newcommand{\titlefntext}[2]{%
  \begingroup
  \renewcommand{\thefootnote}{#1}%
  \footnotetext[0]{#2}%
  \endgroup
}

\begin{document}

\twocolumn[{%
\begin{center}
{\LARGE\bfseries What Would a Specification Have Caught?\\[4pt]
An Empirical Census of Degenerate-State Defects in a Quant Library\par}
\vspace{1.0em}
{\large Yang Ye\textsuperscript{*}\par}
\vspace{0.35em}
{\small v0.2 (December 2, 2026)\textsuperscript{\dag}\par}
\vspace{1.4em}
\end{center}
}]
\titlefntext{*}{Runchee Technology. Email: \href{mailto:yy@runchee.com}{\texttt{yy@runchee.com}}.\\
ORCID: \href{https://orcid.org/0000-0003-3431-6276}{\mbox{0000-0003-3431-6276}}.}
\titlefntext{\dag}{Prior version: v0.1 (November 25, 2026; draft revised through November 30, 2026).}

\begin{abstract}
Quant libraries test pricing code against reference values on generic
states, which systematically misses degenerate inputs. We ask how many
historical defects a specification-first property list (domain totality,
consistency limits under parameter degeneration, model-free bounds,
monotonicity) would have flagged. A retrospective census of the merged
pull requests of \ql{} (2016--2026; 1{,}821 merged at harvest) classifies
274 real behavior-affecting bug fixes. In the least-biased seed batch,
\textbf{29.4\% (37/126; 95\% CI 22--38\%) are of a kind a
specification-level property flags} (27.9\%, 34/122, before a
completeness audit added four rows; 25.7\%, 29/113, if the rows the
census labels as memory defects are excluded); pooled batches give 53.6\%, an upper
bound only, since three batches oversample boundary-shaped defects. A
second classification of 290 defects by \emph{detection method}
(two LLM rater sessions of one model, $\kappa = 0.784$) finds that in the
P1 batch only 4.0\% needed a non-trivial
mathematical derivation, while the largest catchable bucket (23.0\%) is
branch/domain coverage of the kind property-based testing targets. A live
audit of the current tree with the same property list ledgered 30
findings, 17 of which have a merged upstream fix (as of 2026-12-05). The census yields a
defect taxonomy, a detection-economics matrix and a reusable review
checklist, archived as an artifact (DOI~\ArtifactDOI).

\vspace{1em}

\vspace{0.5em}
\noindent\textbf{arXiv categories:} q-fin.CP (primary); cs.SE
\end{abstract}

\section{Introduction}\label{sec:intro}

\subsection{The bug that motivated the audit}

\ql{}~\cite{quantlib} \pr{2954}~\cite{qlpr2954} (merged 2026-10-29; the PR's
author discloses AI assistance from Claude Code and Codex) fixed
\texttt{TurnbullWakemanAsianEngine}~\cite{turnbullwakeman1991} in two fully degenerate states. With
every fixing in the past and an out-of-the-money strike,
\texttt{times.back()} read an empty vector and the engine segfaulted: the
in-the-money strikes had an early return, the out-of-the-money strikes did
not. With the only remaining fixing today and curves referenced to today,
converting total variance to volatility divided by zero and returned NaN.
The same PR also fixed a silent semantic defect: the zero-variance
out-of-the-money put returned delta $= 1$ where the correct value is $0$.

None of these states is exotic. ``All fixings realized'' is the routine
state of a running Asian option on its last day. A zero-volatility input is
a documented degenerate state for which \ql{}'s own Black calculator
carries explicit guards. The failures were invisible to the test
suite because the suite checked reference values on generic states, not
behavior at the edges of the domain.

\subsection{The thesis under evaluation}

Model-guided development holds that each pricing routine carries an
\emph{obligation set} a correct implementation must satisfy
(Section~\ref{sec:obligations}). When the obligation set is written
\emph{first}, a missing branch is an unmet obligation that localizes the gap,
and a limit obligation often \emph{derives} the fix as the unique consistent
value. This paper asks the population-level question, retrospectively: of
the defects that actually occurred, how many were of a kind such a list
flags?

\subsection{Method and results}

\begin{figure*}[t]
\centering
\includegraphics[width=0.96\textwidth]{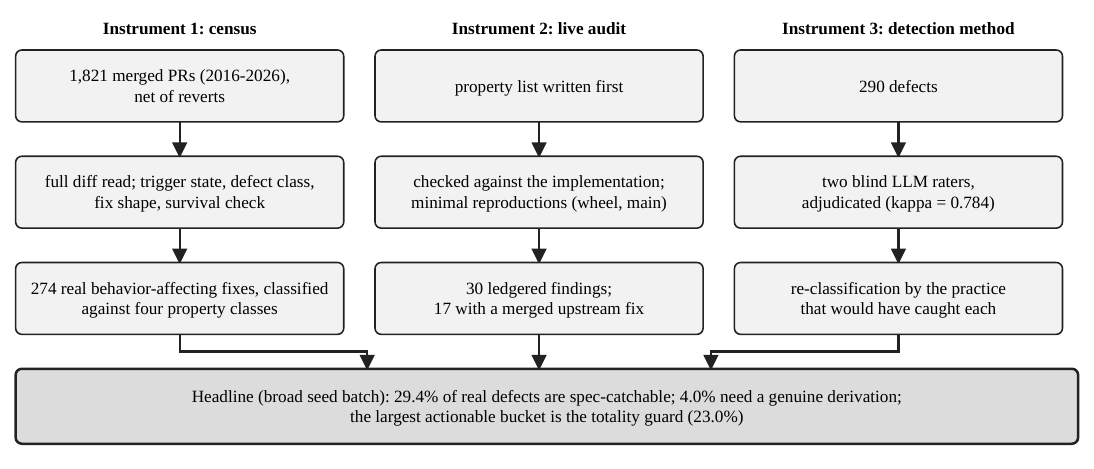}
\caption{The three instruments of the study and what each feeds into the headline rate.}
\label{fig:instruments}
\end{figure*}

Three instruments (Figure~\ref{fig:instruments}). (1)~An exhaustive census of every surviving (net of
reverts) merged PR in lballabio/\ql{}: 1{,}821 PRs at the original harvest (2016--2026; the full
PR universe was independently re-confirmed at 2{,}196 entities, see
Section~\ref{sec:census}), revert reconciliation, and deep-dive
classification of 274 real behavior-affecting bug fixes against
the four property classes (Section~\ref{sec:census}). (2)~A live audit of
the current tree: the property list written first, then checked against the
implementation, with minimal reproductions on the released wheel and a
from-source build of the main branch (Section~\ref{sec:live}). (3)~A
detection-method re-classification of all 290 defects by the kind of
engineering practice that would have caught each, rated blind by two
LLM rater sessions and adjudicated (Section~\ref{sec:method-taxonomy}).
All classification in this paper was done by LLM agent sessions, with
the author spot-checking; Section~\ref{sec:howfound} describes the
agent setup, the prompts and the procedure so that the practice can be
repeated, and Section~\ref{sec:threats} discusses what the use of LLM
raters implies.

The census answer, from the broad seed batch (``P1'', the
least-biased of the four, and the one on which blind re-rating showed
no net movement, Section~\ref{sec:reliability}):
\textbf{29.4\% (37/126; Wilson 95\% CI 22--38\%) of real historical
defects are spec-catchable}, or 27.9\% (34/122) before the completeness audit of
Section~\ref{sec:census} added four rows; 25.7\% (29/113) if the rows the
census labels as memory defects are excluded (Section~\ref{sec:threats}). Pooled over all four seed batches the rate
rises to 53.6\% (147/274), reported only as an upper bound, since the
other batches were seeded by deliberately searching for
boundary/totality-shaped defects.

The live pipeline ledgered 30 findings
(Section~\ref{sec:live}). As of 2026-12-05, seventeen have a merged upstream
fix: eight through our own PRs (\pr{2976} for two, \pr{3005}, \pr{3021},
\pr{3069}, \pr{3072}, \pr{3073}, \pr{3097}), eight through other contributors' PRs
for issues we raised (\pr{2993} for two, \pr{2998}, \pr{3008},
\pr{3010}, \pr{3017}, \pr{3045}, \pr{3076}), and one fixed upstream independently
of us (\pr{2886}); three more have a fix PR open;
Section~\ref{sec:method-taxonomy} reports the generic-vs-quant-specific
oracle split of the full count.

The detection-method taxonomy reaches
substantial agreement between its two LLM raters ($\kappa = 0.784$; the
math-shape taxonomy reached $0.53$ on a different sample) and prices the engineering: genuine mathematical
derivation is needed for only 4.0\% of real defects (P1 batch); the largest
actionable bucket, totality-guard (23.0\%), is branch/domain coverage ---
the degenerate-state generation that property-based testing targets
(Section~\ref{sec:economics}); the rest of what is catchable at
all is numerical-hygiene pattern-matching, static analysis or a
model-free bound check.

\section{The obligation set}\label{sec:obligations}

Four property classes, used here as the census classifier:

\begin{enumerate}
\item \textbf{Domain totality.} Every documented input state yields a
defined, finite result. Degenerate states are enumerated explicitly: zero
variance or volatility, zero rate or dividend, zero or negative carry,
expiry today, empty or fully realized fixings, single-element grids,
extreme parameters.
\item \textbf{Consistency limits.} As parameters degenerate
($\sigma \to 0$, mean reversion $a \to 0$, $T \to 0$, $r = q$,
$\rho \to \pm 1$), the output converges to the known consistent value,
derived from the formula by limit algebra; greek conventions follow.
\item \textbf{Model-free bounds.} American $\geq$ undiscounted intrinsic;
European $\geq$ the Jensen forward-intrinsic
$(Se^{-qT} - K DF)^{+}$ for calls, $(K DF - Se^{-qT})^{+}$ for puts;
$\gamma \geq 0$ for long vanilla payoffs in one-dimensional diffusion
models; CDFs in $[0,1]$; discount factors positive (and at most 1 when
rates are non-negative).
\item \textbf{Monotonicity.} Vanilla price non-decreasing in volatility;
maturity ordering preserved; schedule dates strictly increasing.
\end{enumerate}

Two methodological disciplines apply throughout. First, \emph{specifications
are chosen or measured, and the document says which}: bounds used in scans
must themselves be correct (Section~\ref{sec:scans} records two scan
failures caused by mis-specified bounds). Second, \emph{negative results are
required}: implementation slips that no property class catches are
first-class census rows, not footnotes.

\section{Instrument 1: the census}\label{sec:census}

\subsection{Universe and revert reconciliation}

lballabio/\ql{} reached PR/issue number 2{,}970/2{,}969 at census time ---
GitHub PRs and issues share one number sequence per repository, so this is
a ceiling, not a count. Independently re-harvesting the full PR population
via the GraphQL API gives \textbf{2{,}196 PR entities}
on 2026-10-31 (${1{,}830}$ merged as of the completeness audit below,
\textbf{1{,}821} merged at the original harvest, 2016-01-08 to
2026-10-29). Revert
reconciliation used three checks (title regex; commit-message scan mapped
through merge subjects; content-survival spot checks via
\texttt{git log -S}) \emph{plus a fourth check added by this census}: a
full GraphQL body scan of all 1{,}821 merged PRs, prompted by the discovery
that ``Roll back lazy frc'' (\pr{471}) names its revert targets only in the
body. The four checks together resolved four revert pairs covering nine PRs
(Section~\ref{sec:chains}); the surviving universe is
$1{,}821 - 9 =$ \textbf{1{,}812 PRs}, every one classified or recorded with a reason ---
independently re-confirmed exactly (zero missing, zero stale rows) by the
same re-harvest.

\paragraph{Source-completeness audit.} We re-derived the entire funnel
from raw GitHub data rather than trusting the census's own files. This
found that
230 of the 1{,}812 rows had never actually been triaged --- harvested with
only a number, title and merge date, no \texttt{pr\_type} or classification
of any kind recorded --- a gap the original ``1{,}398 record-only'' figure
silently absorbed alongside the 1{,}168 rows that genuinely were triaged.
Of the 230, 219 provably touch only test, build or documentation files
(safe by construction, since there is no production-code change to hide a
defect in); the remaining 11 touch core \ql{} source and received
individual diff review. That review surfaced one new real-fix row, the
defective-fix chain \pr{2908} $\to$ \pr{2940} (Section~\ref{sec:chains});
\pr{2940} itself merged on 2026-10-23, inside the harvest window, but had
never been triaged. The re-harvest of the PR universe added three more
real-fix rows, PRs that merged after the original harvest cutoff
(\pr{2915}, a Leisen-Reimer tree crash on a legal deep-in-the-money state;
\pr{2958}, an unbounded-recursion stack overflow in the adaptive
Gauss--Kronrod integrator; \pr{2960}, a variance-swap engine ignoring the
dividend yield across its entire nonzero domain). All 4 new rows were added
to the P1 batch after the blind re-rating sample had been drawn (three of
the four are spec-catchable). The headline moved
27.9\%$\to$29.4\% (P1); we report both, since the four added rows were
classified after the hypothesis was known and were not blind re-rated.

The audit re-verified the PR universe and the 230 untriaged rows, not the
triage reasons of the 1{,}168 record-only rows (Section~\ref{sec:threats}).
Within that scope the census was not missing a large hidden population,
only the ordinary margin of a PR-history snapshot.

Three infrastructure findings shaped the harvest and are recorded as
methodology contributions: (i)~\ql{} carries \emph{no} defect labels (no
\texttt{bug}/\texttt{crash}/\texttt{core} exist), so label-based sweeps have
zero recall; (ii)~merges use three styles (merge-commit, squash,
rebase-and-merge), so subject-based PR-to-commit mapping covers only
${\sim}826/1821$ PRs and the \texttt{commits/<sha>/pulls} API must be used
instead (it resolved 130/138 rebase-merged commits); (iii)~body-only revert
mentions exist and are invisible to the standard checks.

\subsection{Classification}

414 rows received deep-dive treatment in the original pass (421 rows,
420 distinct PRs, after the completeness audit; the census file then holds
1{,}816 rows, 1{,}815 distinct PRs, since
\pr{2940} appears both as a triage-gap row and as the chain row; the
real-fix counts key by PR number) (full diff read, trigger state,
defect class, fix shape, per-obligation verdict, content-survival check).
The type distribution: 85 bug-fix refiles, 61 silent-numeric, 42 new
engines/pricers, 37 date-handling, 36 theoretical extensions, 36
boundary-edge, 32 numerical methods, 30 crash/memory, 19
accuracy/robustness, 15 domain errors, 12 numeric-affecting refactorings,
6 interpolation, 3 formula corrections. The remaining 1{,}398 rows of the original pass were record-only: 1{,}168
with a stated triage reason and 230 untriaged until the completeness audit
above. Two of the four seeds were assembled by rule-based
search: 44 of the 166 rows of the P1 seed (26.5\%) and 79 of the 142 rows of
the edge seed (55.6\%) turned out not to be behavior-affecting bug fixes.
The two refile batches (248 and 82 rows) are by construction the converse,
seeds for mathematical content of which 73.8\% and 75.6\% were not bug
fixes; their non-fix share is not a seed-misclassification rate in the
same sense. Every mis-seeded PR is retained as record-only, never dropped,
and flagged per row.

\subsection{Closure}

Closure criteria: (a)~keyword-family re-run over all states returned 171
merged-state hits, zero of them outside the census (0 orphans);
(b)~code-history backfill covered all 16 pricing-engine directories of
the pinned tree, plus the experimental tree and the yield and volatility
term-structure directories, resolving
130/138 PR-reference-less fix-shaped commits to census PRs (the remaining 8
are maintainer direct-pushes, all record-only); (c)~two independent query
approaches (state-complete GraphQL harvest vs.\ keyword + backfill) agree
on the row set; (d)~content-survival checks passed on every deep-dive row
against the pinned HEAD, with one genuine retirement
(\texttt{MultiCurveSensitivities}, \pr{95}) and the \pr{427} revert
(Section~\ref{sec:chains}).

\section{Instrument 2: the live audit and the scan bundles}\label{sec:live}

\subsection{Round 1: the Asian family}

The property list of Section~\ref{sec:obligations} was written first, then
checked against the arithmetic-average engines on the main branch. Two
confirmed defects in \texttt{ChoiAsianEngine}~\cite{choi2018}, both reproducing on the
released 1.44 wheel and on a from-source build of the main branch, filed
upstream as \pr{2976}~\cite{qlpr2976}:

\begin{enumerate}
\item \textbf{Zero variance $\Rightarrow$ NaN correlation.} The pairwise
correlation $v_{\min(i,j)} / \sqrt{v_i v_j}$ evaluates to $0/0$ on a
zero-volatility surface and the engine throws \texttt{invalid correlation
matrix \ldots -nan}. The fix partitions deterministic fixings out of the
stochastic basket and folds their forwards into the strike, the exact
continuous extension (closed form when all fixings are deterministic; the
Black formula when one stochastic fixing remains).
\item \textbf{Negative effective strike refused.} For a deep in-the-money
running average the engine throws \texttt{effective strike should to be
positive} [sic, release 1.44], although exercise is guaranteed: the average is bounded below by
the accrued average, so the call pays its expected excess over the strike
\cite{haug2006} and the put is worthless. The identical state prices at
$82.937$ on \texttt{TurnbullWakemanAsianEngine}: a cross-engine consistency
violation, the obligation class \pr{2954} itself establishes.
\end{enumerate}

One candidate was honestly downgraded: the Turnbull--Wakeman
$\sqrt{\log(E_2/E_1^2)}$ can round to NaN at zero volatility, but only when
two forwards agree to ${\sim}10^{-13}$ relative; realistic curves price
fine (an fp precision edge of the species the maintainers fixed for G2
variance in \pr{2885}, low severity).

Positive controls, reported at the same cost as the findings: the
Turnbull--Wakeman kink conventions (correct on the main branch), the Monte-Carlo fixing-edge filter, the
barrier in$+$out $=$ vanilla identity at the touch, and the absence of any
discrete-vs-continuous averaging substitution in the family. Rounds 2--3
(vanilla boundaries, schedule edges) were all-pass, with one
version-pinned note: Bjerksund--Stensland's zero-volatility NaN reproduces
on the 1.44 release but not on the main branch, where commit
\texttt{21ea9b688} (after 1.44) fixed it.
Round 4 found no defect of its own: it turned the census into scan recipes (one per defect species) and demonstrated the bounds scan, which is bundle~A below.

\subsection{The scan bundles}\label{sec:scans}

The census's defect species became scan recipes, executed as three bundles
over the released wheel (1.44) and the pinned source. Table~\ref{tab:scans} gives scale and outcome.

\begin{table*}[!t]
\centering\small
\begin{tabular}{@{}p{2.6cm}p{3.2cm}p{4.0cm}p{4.4cm}@{}}
\toprule
Bundle & Scale & Result & New findings \\
\midrule
A: bounds, greeks-vs-self-FD, cross-engine & 8{,}316 prices; 96 states
$\times$ 4 engines; 648 states $\times$ 6 engine pairs &
2 known-species hits (\pr{2856} lookback NaN at $r{=}q$; the \pr{2914}
gamma face with $O(\mathrm{d}x^2)$ convergence); cross-engine European
clean to 0.13\% & 1 (Bjerksund--Stensland ${\sim}2.4\%$ below the
binomial/FD consensus at low-vol early exercise) \\
B: calendar, schedule, enum totality & 74 calendars $\times$ 7{,}670 days
$=$ 567{,}580 day-slots (69.8M assertions); 4{,}400 schedules; all 985
library \texttt{.cpp} files under \texttt{-Wswitch-enum} &
calendars clean (positive control) & 3 (\texttt{Zero}+endOfMonth
wrong-error crash, all 440 combos; \texttt{ThirdWednesdayInclusive}
rejected as ``unknown rule'', live for five years since the enum value was added in 2021, the \pr{1974} species; a
\texttt{catbond} switch gap) \\
C: interpolation degenerate grids & 288 verdict rows over every Python-
reachable interpolator & \pr{2952} reproduced on the wheel (fixed on the
main branch, \texttt{32de8d923}); \pr{390} confirmed fixed & 4 (Lagrange
silent NaN at a knot $x{=}0$, live on the main branch; monotone-cubic range
overshoot; ConvexMonotone knot semantics; SABR negative-vol silent fit; a
fifth candidate, unsorted-grid \texttt{Bilinear}, was struck as documented
behavior) \\
\bottomrule
\end{tabular}
\caption{Scan bundles. Species coverage: totality (A, C), consistency
limits (formal core), bounds (A), cross-engine (A), interpolation (C),
calendar (B), schedule (B), enum totality (B), greeks-vs-self-FD (A).
Five of the eight new candidates are ledgered findings
(Section~\ref{sec:rounds56}); the bundle-A Bjerksund--Stensland envelope
and the bundle-C monotone-cubic and ConvexMonotone notes were recorded as
observations or documented behavior and are not counted.}
\label{tab:scans}
\end{table*}

Two scan-methodology findings are recorded because they are lessons about
specifications themselves: (i)~NaN launders through bound checks (a naive
scan reported zero violations while every price was NaN), so bound checks
must assert finiteness first; (ii)~the first-draft European put bound used
$DF\,(K-S)^{+}$ and produced hundreds of false positives; the correct
model-free bound is the Jensen forward-intrinsic. Scan bounds are
specifications and need the same care as engine obligations.

\subsection{Rounds 5--6 and the per-PR re-audit}\label{sec:rounds56}

Round~5 inventoried 32 closed-form routines, derived each one's value at a
degenerate parameter independently of the code (by hand or in
arbitrary-precision arithmetic), and compared \ql{}'s output at and near
it: 13 passed, 3 were ruled out, and the failures resolve to 11 findings.
Round~6 priced identical contracts through every engine of the
one-factor Gaussian swaption family and of the CDS family, after first
writing down what must agree and to what tolerance (6{,}480 swaption
contracts across 11 engine configurations, a 3{,}888-price G2++
factor-label symmetry sweep, 432 CDS states across 3 engines): 5
findings. Separately, a per-PR re-audit of 59 merged historical PRs
(re-deriving what each change admits and checking it on the current tree)
left six live residuals. Every finding was reproduced in C++ against a
from-source build of the main branch at a pinned commit, and on the 1.44
wheel where the routine is reachable from Python.

\paragraph{Provenance of the 30 ledgered findings.} Two come from Round~1
(F2, F3); five from scan bundles B and C (B-B1, B-B2, B-B3, B-C1, B-C4);
six from the per-PR re-audit (C-166, R104-O4, R191-F1, R308-F1, R426-O6,
R426-O9); one from applying the bound obligations to the finite-difference
Heston engine (F-FDHESTON-EX); and sixteen from rounds 5--6. Identifiers
are the ledger's: the prefix names the Round-1 audit (F), the scan bundle
(B-), the round (R5, R6), or the re-audited PR (C-\emph{nnn},
R\emph{nnn}). The sibling-guard-asymmetry PRs of
Section~\ref{sec:empirical} came from a separate pass and are not among
the 30. Upstream states below are as of 2026-12-05.

\section{Empirical results}\label{sec:empirical}

\subsection{The headline}

\begin{table}[t]
\centering\small
\begin{tabular}{@{}lrr@{}}
\toprule
Property class & caught & share of 126 \\
\midrule
Domain totality & 25 & 19.8\% \\
Consistency limit & 9 & 7.1\% \\
Model-free bound & 2 & 1.6\% \\
Monotonicity & 1 & 0.8\% \\
\midrule
\textbf{Spec-catchable} & \textbf{37} & \textbf{29.4\%} \\
None (implementation slip) & 89 & 70.6\% \\
\bottomrule
\end{tabular}
\caption{Spec-catchability of real, behavior-affecting bug fixes (P1 seed
batch) --- primary estimate, the least-biased seed. Before the
completeness audit added four rows the batch stood at 34/122 (27.9\%), the
version blind re-rating sampled, apart from one row relabelled afterwards
(Section~\ref{sec:reliability}).}
\label{tab:headline}
\end{table}

\begin{table}[t]
\centering\small
\begin{tabular}{@{}lrr@{}}
\toprule
Property class & caught & share of 274 \\
\midrule
Domain totality & 80 & 29.2\% \\
Consistency limit & 49 & 17.9\% \\
Model-free bound & 14 & 5.1\% \\
Monotonicity & 4 & 1.5\% \\
\midrule
\textbf{Spec-catchable} & \textbf{147} & \textbf{53.6\%} \\
None (implementation slip) & 127 & 46.4\% \\
\bottomrule
\end{tabular}
\caption{Pooled across all four seed batches --- an upper bound, not a
second independent estimate (Section~\ref{sec:reliability}).}
\label{tab:headline-pooled}
\end{table}

\begin{figure*}[t]
\centering
\includegraphics[width=0.96\textwidth]{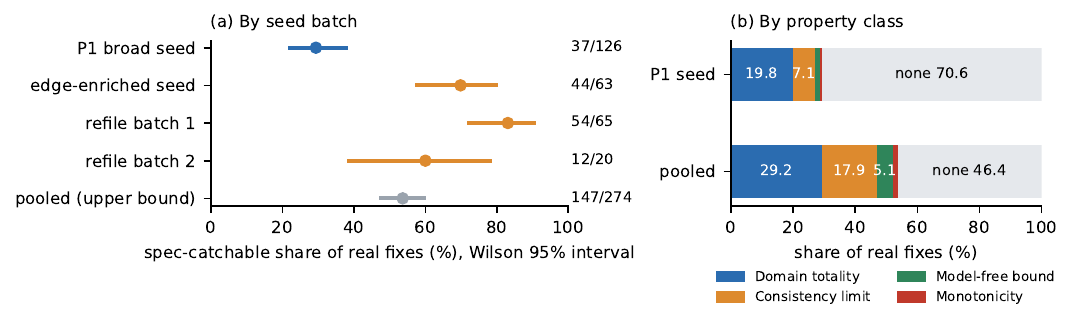}
\caption{The headline by seed batch and by property class. (a) Spec-catchable share with Wilson 95\% intervals; the P1 broad seed is the primary estimate, the other three batches oversample what a specification catches, and the pooled rate is an upper bound. (b) Composition of the caught fixes in the P1 seed and pooled (Tables~\ref{tab:headline} and~\ref{tab:headline-pooled}).}
\label{fig:headline}
\end{figure*}

Per-batch rates (Figure~\ref{fig:headline}), with the selection effects disclosed: the broad P1 seed
gives 37/126 $= 29.4\%$ (the least-biased single estimate, and the one on which blind re-rating
showed no net movement, Section~\ref{sec:reliability});
the edge-enriched seed 44/63 $= 69.8\%$; the two refile batches 54/65
$= 83.1\%$ and 12/20 $= 60.0\%$. One non-P1 batch was seeded by searching
for edge-state fixes; the other two are refiles of a seed for
mathematical content whose rows turned out to be bug fixes. All three
oversample what a specification catches, and their labels dropped 15--20
points under blind re-rating (Section~\ref{sec:reliability}); the pooled rate therefore
bounds the method's best case rather than estimating its typical case,
and the P1 rate is the number reported in the abstract. Over the 274
real-fix rows, the recorded discovery channel (the \texttt{found\_by} field)
is: 166 unknown or undeclared, 78 user-production (one of them a
performance investigation rather than a correctness check), 18 test, 8
static-tool and 4 AI-assisted.

\subsection{Reliability check: independent blind re-rating}\label{sec:reliability}

A single rater's spec-catchability judgment is retrospective by
construction: the rater already knows a historical defect occurred, then
decides which property would have caught it. To measure, not assume, how reliable that call is, a second rater --- an
LLM agent, run as 10 independent sessions of 14 rows each, blind to the
original labels,
given only each PR's number, title, and merged diff, and explicitly
forbidden from reading the census's own classification files --- independently
re-classified a stratified random sample of 140/270 rows (seed 20261031,
quota proportional to each batch's population share; this sample predates
the source-completeness audit of Section~\ref{sec:census}, which added 4
rows to the 270-row population it was drawn from). Raw agreement on the
five-class verdict was 69.1\% (94/136 comparable rows; four rows the
independent rater judged not to be bug fixes are left out, and 94/140 $=
67.1\%$ counts them as disagreements. Three carry catchable labels
(\pr{2655}, \pr{1117}, \pr{1478}) and none was adjudicated or removed;
dropping all four gives 37/125 $= 29.6\%$ for P1 and 144/270 $= 53.3\%$
pooled), Cohen's~\cite{cohen1960} $\kappa = 0.53$ (``moderate'' on the Landis--Koch
scale~\cite{landiskoch1977}) --- well above chance ($p_e =
0.34$), confirming the taxonomy carries real signal, with disagreement
concentrated in two boundary confusions: totality versus implementation
slip (is a missing branch for a legal input a structural gap, or does the
specific wrong value still require formula knowledge to recognize?), and
consistency limit versus totality/implementation slip (is a degenerate but
discrete input state a limit, or simply an unhandled case?).

\begin{figure*}[t]
\centering
\includegraphics[width=0.96\textwidth]{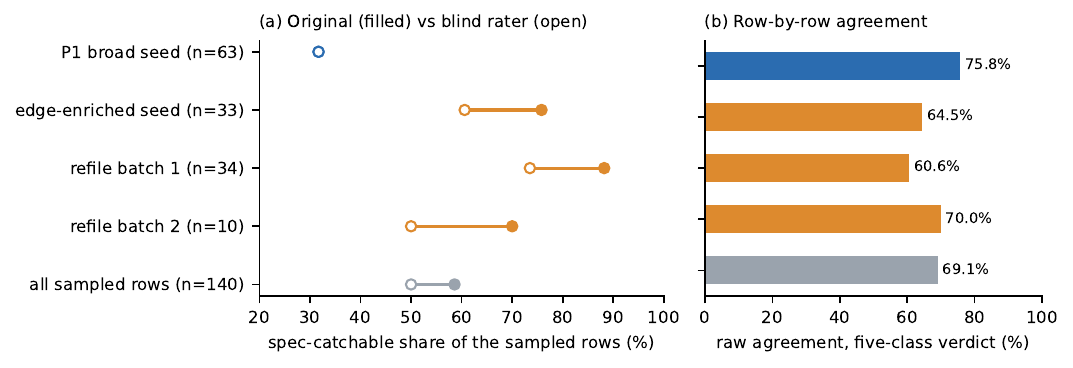}
\caption{Blind re-rating by seed batch (140 sampled rows). (a) Share of the sampled rows marked spec-catchable by the original rater (filled) and by the blind rater (open): the two coincide for the P1 batch and differ by 15--20 percentage points for the three batches assembled later. (b) Raw agreement on the five-class verdict; the last bar is the 94 of 136 comparable rows.}
\label{fig:reliability}
\end{figure*}

Crucially, the
disagreement (Figure~\ref{fig:reliability}) was not uniform across seed batches: the P1 batch had both the
highest inter-rater agreement (75.8\%) and no net headline movement under
re-rating: both raters marked 20 of the 63 sampled P1 rows spec-catchable
(31.7\%), though they agreed row by row on only 47 of the 62 rows both rated
(75.8\%; the
batch's population rate was 27.9\% before the completeness audit). The
equal totals are a net: of the 62 comparable rows, 14 were catchable for
both raters, 6 for the original rater only and 6 for the blind rater
only. One label changed after the re-rating: \pr{528} was relabelled from
consistency limit to implementation slip on 2026-10-31 by adopting the blind
rater's verdict, taking the batch from 35/122 (28.7\%) to 34/122 (27.9\%).

The re-rating measures agreement between two
LLM sessions, not validity.
Across
the whole sample the original labels were catchable at 58.6\% and the
independent rater's at 50.0\%, while the other three
batches' headline rates dropped 15--20 percentage points under independent
re-rating. This batch-level reliability gap is the empirical basis for
reporting the P1 rate, not the pooled rate, as the paper's primary estimate
(full analysis: \artifact{docs/interrater-review.md}).

\subsection{What the 70.6\% (P1) / 46.4\% (pooled) negatives look like}

Wrong-formula-term slips (\pr{528}: Hagan--West convex-monotone weights
swapped \cite{haganwest2006}); sign conventions behind self-confirming
caches (\pr{1104}: 19 cached reference thetas all wrong in sign);
wrong holiday tables (data errors, irreducibly outside any property class);
enum-totality gaps; constructor/init asymmetry. The scoping statement:
property specifications catch the \emph{architecture} of defects (missing
domains, wrong limits, broken bounds), not algebra typos.

\subsection{Defective-fix chains}\label{sec:chains}

The obligation set constrains fixes as well as bugs. \pr{2410} fixed a
GsrProcessCore crash by storing references to temporaries; the fix itself
broke calibration and was reverted in \pr{2417} within five days; the
correct re-fix \pr{2418} landed eleven days after the revert. A consistency-limit
obligation (calibration must reproduce market inputs) would have flagged
the broken fix \pr{2410}; the census row for the surviving re-fix
\pr{2418} is itself an implementation slip, in no property class. The register holds three further revert pairs (four in all, covering
nine PRs) and further fix-of-a-fix chains, including \pr{427}$+$\pr{465} $\to$ \pr{471} $\to$
\pr{1566} (a five-year re-land), \pr{1381} $\to$ \pr{1482} (the author's
own reversion after refitting against market skews), and the newest member,
found by the source-completeness audit of Section~\ref{sec:census}:
\pr{2908} $\to$ \pr{2940}. \pr{2908} fixed a non-central chi-square CDF
underflow in the Heston variance mesher; the fix made the CDF converge for
small-vol-of-vol states that previously fell safely to a default mesh, but
for sufficiently narrow variance distributions the newly-converged quantile
grid was silently \emph{worse} than that default fallback (a volatility
estimate 17\% off in one regression test). A performance investigation,
not a correctness audit, caught it a few hours later, the same day, in \pr{2940}. A
specification-level property at the model's own small-vol-of-vol
degenerate limit would have caught both \pr{2908}'s original bug and this
one (the census labels \pr{2908} a bound defect and \pr{2940} a totality
defect), since both are failures to route a narrow variance distribution to
its known-correct simplified treatment.

\subsection{Case studies}\label{sec:cases}

\begin{enumerate}
\item \textbf{\pr{2599} (Vasicek).} \texttt{A(t,T)} was hardcoded to
$0.0$ for $a < \sqrt{\varepsilon}$. The correct value is the
$a \to 0$ limit
$A = \exp(-\tfrac{1}{2}\lambda\sigma\tau^2 + \sigma^2\tau^3/6)$: the limit
\emph{derives} the fix. Every zero bond priced at zero before it.
\item \textbf{\pr{2829} (Black ITM probability).} The $\sigma = 0$ branch
had an inverted comparator (returned 1 when out of the money); the
Bachelier sibling returned a distance rather than an indicator. Two
engines, one specification, two different wrong answers.
\item \textbf{\pr{2885} (G2 variance cancellation).} Catastrophic
cancellation at small mean reversion: a discount factor off by a factor of
$6.6 \times 10^{4}$, caught by the bound $0 \leq P$.
\item \textbf{\pr{2722} (ziggurat parenthesization).} A biased sampled
distribution that existing statistical regression tests never caught;
exact scripted draws did. Property tests have finite power.
\item \textbf{\pr{2954}.} The motivating bug: silent semantics (OTM put
delta $= 1$) alongside the crash; the obligation set localizes both and
derives the fix.
\item \textbf{\pr{2814}, \pr{2813}, \pr{2914}.} The 2026 cluster: a
Bjerksund--Stensland $0 \cdot \infty$ limit at an interior parameter
surface; QD$+$ Americans priced below intrinsic, found by a systematic
property sweep; an FD undershoot whose greeks were deliberately left
un-floored with in-code disclosure.
\item \textbf{\pr{2739} (Ju--Zhong) and \pr{1512} (Andersen--Lake--
Offengenden).} Two further $r \to 0$ / endpoint \texttt{NaN}s in
American-exercise engines: in each case the limit value fixes the branch
and is the natural regression-oracle value.
\item \textbf{Issue \#2868/\pr{2876} and issue \#2870/\pr{2880}
(partial-time barrier).} An in--out-parity violation on the put side
(\pr{2876}; the census class is bound) and a degenerate-correlation
\texttt{NaN} at $\rho = \pm 1$ (\pr{2880}; the census class is
consistency limit).
\item \textbf{R5-FK (our issue \#3018; fixed by \pr{3045} of another
contributor, after which our \pr{3020} was closed as already fixed) and
R5-HESTON (\pr{3021}).}
Removable singularities at $\beta=1$/$\nu=0$ in the Le Floc'h--Kennedy SABR
vol, and a small-vol-of-vol Taylor branch present in one Heston engine and
absent from three siblings --- both consistency-limit species: the limit
value exists and the branch is missing.
\item \textbf{\pr{3005} (finite-difference American exercise floor).} A
model-free bound violation found by the same obligation set applied to
\texttt{FdHestonVanillaEngine}: the monotone-cubic interpolant used to read
the price off at the spot can undershoot the payoff between grid nodes,
despite the step condition enforcing the exercise constraint on the nodes
themselves. The same engine class (\texttt{FdBlackScholesVanillaEngine}) had
already been fixed for this; \texttt{FdHestonVanillaEngine} never received
the equivalent fix. A parameter sweep at the engine's default grid, using a
near-BS-degenerate Heston process to isolate the discretization effect from
genuine stochastic volatility, found 144 of 3{,}696 swept states priced
below intrinsic (worst $\approx 7.3\times10^{-3}$); zero after the fix.
\end{enumerate}

\subsection{The species is live}

The census holds 65 real-fix PRs merged between 2026-09-07 and
2026-10-29; 37 of them are consistency-limit or
bound defects (all batches, so selection-enriched). Several were found by a round-trip methodology (price
with \texttt{blackFormula}, feed the result back, check the library accepts
its own output) that the consistency-limit obligation formalizes. The live audit added two more in one session (\pr{2976}), and the
sibling-guard-asymmetry pattern surfaced by the audit, applied across the
rest of the pricing-engine tree, added five more merged fixes of ours
(\pr{2996}, \pr{2997}, \pr{2999}--\pr{3001}), found independently of the
census and outside the 30 ledgered findings.

\subsection{Re-classification by detection method}\label{sec:method-taxonomy}

The spec\_catch taxonomy of Section~\ref{sec:empirical} classifies defects by
\emph{mathematical shape} (totality, consistency limit, bound, monotonicity,
implementation slip). It does not map onto \emph{engineering cost}:
``consistency limit'' groups together a one-line \texttt{expm1} substitution
and a multi-page model-specific derivation, which cost wildly different
amounts to supply. We re-classified every defect on the books --- all 290
(274 historical real-fix rows plus the 16 findings of rounds 5--6,
Section~\ref{sec:rounds56}) --- along a different axis: what kind of engineering
practice would actually have caught or fixed it, in seven buckets of
increasing sophistication: static-check, totality-guard, bound-invariant,
numerical-hygiene, cross-engine-check, derived-limit, pure-slip (full definitions: \artifact{docs/method-taxonomy.md}).

\textbf{Method.} Two LLM rater sessions (Claude-family agents; rater A
and rater B ran on the same model, and the logs do not record its exact
version) classified all 290 rows blind (title and diff/description only,
no access to each other's answers); each rater ran as ten parallel chunk
sessions of 29 rows (one of rater A's chunks returned 26 of its 29 rows, and
the other three were rated in a separate session). The
46 rows (15.9\%) whose full labels differed went to a third adjudication
pass (Claude Opus), given both raters' justifications and the original content, free to
propose its own answer where both raters had missed something (it did
once, for \pr{1142}; elsewhere it chose among or combined the raters'
buckets).

\textbf{Reliability.} Agreement on the primary (first-listed) bucket was
85.5\% (248/290), Cohen's $\kappa = 0.784$ (``substantial,''
Landis--Koch). Spec\_catch reached $\kappa = 0.53$ (``moderate,''
Section~\ref{sec:reliability}), but the two are not directly comparable:
different class sets, samples (290 vs.\ 136 rows) and instructions, and
this taxonomy was designed after seeing the first one's confusions. Both
are agreement between LLM sessions, not with a human expert.
The dominant confusion was totality-guard versus pure-slip (48\% of
disagreements: is a missing branch for a legal state structural, or is the
specific wrong behavior a formula mistake?), with no other bucket pair
confused meaningfully.

\begin{table}[h]
\centering
\begin{tabular}{@{}lr@{}}
\toprule
Bucket & share of 126 (P1) \\
\midrule
Pure-slip & 61.9\% \\
Totality-guard & 23.0\% \\
Numerical-hygiene & 6.3\% \\
Derived-limit & 4.0\% \\
Bound-invariant & 2.4\% \\
Static-check & 2.4\% \\
Cross-engine-check & 0\% \\
\bottomrule
\end{tabular}
\caption{Detection-method classification, P1 seed (126 real fixes, the
least-biased single batch).}
\label{tab:method-taxonomy}
\end{table}

\begin{figure*}[t]
\centering
\includegraphics[width=0.96\textwidth]{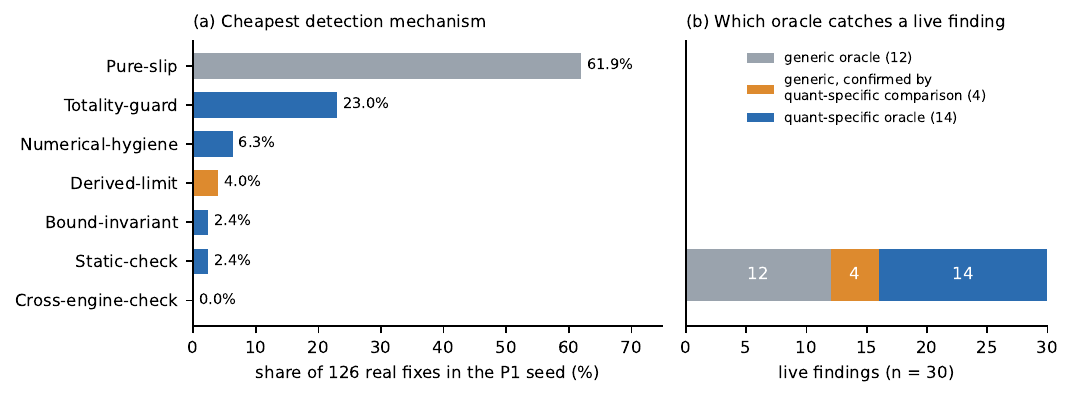}
\caption{(a) Detection-method classification of the 126 real fixes in the P1 seed (Table~\ref{tab:method-taxonomy}). (b) The 30 live findings by the oracle that catches them: 12 by a generic oracle, 4 generic but confirmed only by a quant-specific comparison, 14 only by a quant-specific oracle (Table~\ref{tab:oracle-yield}).}
\label{fig:methods}
\end{figure*}

Pure-slip (61.9\%) is smaller than the math-shape taxonomy's 70.6\%
``none'' because this taxonomy also credits static checks and hygiene
patterns that are not specification properties, and draws the
totality/slip line by a stricter rule; the two numbers answer different
questions. As with the pooled spec\_catch rate, the 16 round-5--6 findings are selection-biased
(found by deliberately targeting degenerate-limit and cross-engine species)
and oversample numerical-hygiene and derived-limit by 5--6$\times$ their
historical rate; they are reported separately, not pooled into
Table~\ref{tab:method-taxonomy} (Figure~\ref{fig:methods}).

The live findings admit one more cut, on the oracle axis: \emph{which oracle
catches each finding?} A \emph{generic} oracle --- non-finite output, an
unexpected exception, a wrong error message, a compiler warning --- is
supplied by any fuzzer or a \texttt{-Wswitch-enum} build; a
\emph{quant-specific} oracle requires knowing the correct answer (a
consistency limit, a model-free bound, a cross-engine comparison) to see
that finite, plausible-looking output is wrong. Of the 30 findings the live
pipeline ledgered (Round~1, the three scan bundles, and rounds 5--6), 12
are catchable by
a purely generic oracle, 4 surface generically but are confirmed only by a
quant-specific comparison (an engine throwing where its sibling prices the
identical state), and 14 --- Table~\ref{tab:oracle-yield} --- need a
quant-specific oracle outright; those 14 are where the formal-oracle
program adds value no generic fuzzer supplies. The count itself is audited:
one bundle-C candidate (unsorted-grid \texttt{BilinearInterpolation}
wrong values) was struck from the ledger as documented behavior --- the
constructor states a sorted-input precondition --- rather than quietly
dropped, a ruling that keeps the rest of the count credible. The split was also tested
empirically: re-running the interpolation and schedule sweeps with the oracle
restricted to generic-only caught every NaN and unexpected-exception row while
remaining blind to the wrong-value rows --- SABR calibration with a negative
input volatility builds silently, with finite and plausible parameters --- so
the generic/quant-specific boundary of Table~\ref{tab:oracle-yield} is not an
after-the-fact labeling but a property of the oracles themselves.

Two further
honesty notes: the 14 concentrate in the sweeps that targeted degenerate
limits and cross-engine families by design, so $14/30$ is the yield of
targeted scans, not an estimate of any rate; and none of the 30 came from
proof-assisted derivation --- the proof assistant's role is to certify the
expected value such an oracle compares against (the Vasicek limit's stable
form is the suggested fix for R5-NS), the proof-assisted mode (Mode~B) defined in Section~\ref{sec:modes}.

Upstream validation spans
both classes: \pr{2976} (F2 generic, F3 quant-specific) is merged and the five
issues we filed for first-round findings (four generic-oracle, and
\#2990, the quant-specific B-C4) are closed as completed, each
with a merged fix: \#2987 by \pr{2998} (flodrick), \#2988 by \pr{3017}
(1AbdullahButt; a second PR, \pr{3081}, was closed unmerged), \#2989 by
\pr{2993} (saanvimundra), \#2990 by \pr{3010} and \#2991 by \pr{3008} (both
csarushan1729) --- the fixes are the contributors', raised by us. Eight of the
fourteen quant-specific findings have a merged fix (F3 and B-C4 above;
R191-F1 by \pr{3073}; R308-F1 by \pr{2886}; F-FDHESTON-EX by \pr{3005};
R5-NS by \pr{3097}; R5-HESTON by \pr{3021}, closing issue \#3019; R426-O9 by \pr{3076}, closing issue \#3071), as do two of
the four mixed ones (R5-FK and R6-G1DJ-BRACKET, below); our \pr{3020} for R5-FK (issue \#3018) was closed
unmerged because the maintainer found it already fixed by \pr{3045}
(jackiectl2, merged first).

Our merged PRs also include \pr{3069} (the R104-O4 optimizer-bounds
finding), \pr{3097} (R5-NS), \pr{3073} (R191-F1, a zero-maturity
guard in the PTD Heston engine) and \pr{3072} (R6-G1DJ-BRACKET, merged
2026-11-30); \pr{2886}, by another contributor, fixed
R308-F1 independently of us; five of our PRs are open
(including \pr{3142} for R5-CIR and \pr{3154} for R5-VEGA0) and
three were closed unmerged (\pr{3020}, \pr{3092}, \pr{3096}). Overall, of 20
PRs we filed at lballabio, 12 are merged, 5 open and 3 closed unmerged; of 11
issues we raised, 10 are closed with a merged fix (one ours, nine
third-party: the six named above, issue \#3091, a lagged-inflation
interpolation offset from the blind campaign, fixed by \pr{3095} of another
contributor, in whose favour our own \pr{3092} was closed, and issue \#3098,
BiCGstab discarding a converged solution when convergence lands on the last
permitted iteration, closed 2026-12-01 by \pr{3132} of another contributor; a
competing third-party PR, \pr{3108}, was closed unmerged; and issue \#3071, the
forward-starting CDS protection of R426-O9, closed 2026-12-03 by \pr{3076} of another
contributor) and 1 is open, with only an open
third-party PR (\#3106: \pr{3123}). Issues \#3091 and \#3098
come from the disclosure waves and are not among the 30 ledgered findings, so
the merged-fix count of 17 is unaffected by them.

The CDS finding R426-O9 had a different course:
it generalizes to protection that starts after the first coupon, which we
identified and filed as issue~\#3071. An outside contributor's PR
(\pr{3076}) fixed it and was merged on 2026-12-03; we closed our own fix
(\pr{3096}) in its favour.

\begin{table*}[!t]
\centering\footnotesize
\begin{tabular}{@{}p{3.1cm}p{4.2cm}>{\raggedright\arraybackslash}p{5.5cm}p{2.4cm}@{}}
\toprule
Finding & Module & Defect & Oracle required \\
\midrule
F3 & \texttt{ChoiAsianEngine} & refuses a negative effective strike; TW
prices the identical state at $82.937$ & cross-engine \\
B-C4 & \texttt{SABRInterpolation} & calibrates silently on a negative input
vol; returns a negative-vol smile & model-free bound (vol $\geq 0$) \\
R191-F1 & PTD Heston engine & relaxed guard admits a one-point grid; prices
5.33 vs intrinsic 10 & intrinsic bound \\
R308-F1 & HullWhite bond option & cancellation cone: an option worth
${\approx}0$ priced at the full forward bond & consistency limit \\
R426-O9 & MidPoint CDS engine & includes coupons the ISDA engine excludes
on weekend-start states & cross-engine \\
F-FDHESTON-EX & \texttt{FdHeston\allowbreak VanillaEngine} & American prices below
intrinsic (no exercise-value floor) & model-free bound \\
R5-NS & Nelson--Siegel/Svensson & factor evaluates to 0 at $\kappa{=}0$
instead of 1 ($+50$\,bp) & consistency limit \\
R5-CIR & \texttt{CoxIngersollRoss::A} & log error amplified by $1/\sigma^2$:
70\% off at $\sigma{=}10^{-9}$ & consistency limit \\
R5-HESTON & COS/PTD/PDF Heston & no small-$\sigma$ characteristic-function
branch (present in \texttt{AnalyticHestonEngine}) & consistency limit \\
R5-VEGA0 & Black/Bachelier vega & vega hard-coded 0 at zero vol; the ATM
right-limit is $DF\,\varphi(0)$ & consistency limit \\
R5-GJR-DIV & \texttt{AnalyticGJRGARCHEngine} & prices in an $(r{-}q)$
no-dividend world: call $=e^{qT}\times$ correct & consistency limit + MC \\
R5-HWCB & HullWhite convexity bias & $(1-e^{-ax})/a$ cancellation:
$+89\%$ at $a=3{\cdot}10^{-16}$ & consistency limit \\
R6-G2-DCF & \texttt{G2SwaptionEngine} & curve day counter as fixed-leg
accrual: Act/360 coupons overstated $\times\,365/360$ & cross-engine \\
R6-TREE-SNAP & \texttt{TreeSwaptionEngine} & date snapping rebuilds the
swap with a lengthened first period & cross-engine \\
\midrule
\multicolumn{4}{@{}p{16.3cm}@{}}{Total: 14 of the 30 findings the live
pipeline ledgered need a quant-specific oracle outright; 12 are catchable
by a purely generic oracle (NaN, unexpected exception, wrong error message,
compiler warning); 4 more surface generically but need a quant-specific
comparison to confirm. Full 30-row table with exclusions:
\artifact{ledger/live-findings-30.md}.} \\
\bottomrule
\end{tabular}
\caption{The live findings a generic fuzzer cannot catch: every finding
whose minimum oracle is a consistency limit, a model-free bound, or a
cross-engine comparison. B-C4 counts as quant-specific because nothing
generic fails: the fit returns finite parameters, and only the bound
``volatility is non-negative'' exposes it. States as of 2026-12-05:
R308-F1 was fixed upstream independently (\pr{2886}); F3 by our merged
\pr{2976}; R191-F1 by our merged \pr{3073}; F-FDHESTON-EX and R5-HESTON by
our merged \pr{3005} and \pr{3021}; R5-NS by our merged \pr{3097};
R426-O9 was filed by us as issue~\#3071 and fixed by an outside contributor's merged PR
(\pr{3076}); R5-CIR has our open \pr{3142}; R5-VEGA0 has our open \pr{3154}.}
\label{tab:oracle-yield}
\end{table*}

\textbf{Implication for formal-verification investment.} Derived-limit ---
the one bucket where a proof assistant adds something structural checks and
pattern-matching cannot --- is only 4.0\% of real defects in the least-biased batch (5/126; 95\% CI
1.7--9.0\%), and stays in the 3--6\% range across every batch. The single
highest-yield bucket, totality-guard (23.0\%, and the largest ``something
catches it'' bucket in every batch), is a branch/domain-coverage problem ---
closer to property-based testing with degenerate-state generators than to
theorem proving. This argues for a specific division of labor: use a proof
assistant or symbolic tool to \emph{derive} a correct degenerate-limit value
once, then ship that
derivation as a cheap runtime check rather than attempting to formally
verify production code at scale; reserve proving effort for the narrow
slice where it is the only thing that works. A directly reusable checklist
derived from this corpus's own numbers is in the artifact
(\artifact{checklist/quant-dev-defect-checklist.md}).

\subsection{The economics of each bucket}\label{sec:economics}

The detection-method buckets are not equally cheap to supply.
Table~\ref{tab:economics} maps each to the cheapest mechanism that
catches it and the off-the-shelf tooling that already exists for that
mechanism.

\begin{table*}[!t]
\centering\footnotesize
\begin{tabular}{@{}p{3.4cm}p{4.6cm}p{5.6cm}@{}}
\toprule
Bucket (P1 share) & Cheapest sufficient mechanism & Off-the-shelf tooling \\
\midrule
Pure-slip (61.9\%) & no cheap structural mechanism; caught by review,
users, or a reference value for the specific state & none off the shelf \\
Totality-guard (23.0\%) & degenerate-state generation with a generic
oracle (non-finite output, unexpected exception) & property-based
testing frameworks \cite{claessen2000,hypothesis,rapidcheck} \\
Numerical-hygiene (6.3\%) & finiteness-first bound assertions;
NaN-laundering sweeps; sanitizer builds & scan harnesses; ASan/UBSan
builds \\
Derived-limit (4.0\%) & derive the limit value once, ship it as a
regression oracle & proof-assisted derivation (Mode~B,
Section~\ref{sec:modes}) \\
Bound-invariant (2.4\%) & bound oracle with a finiteness pre-assert &
the same scan harness \\
Static-check (2.4\%) & compiler switches & \texttt{-Wswitch-enum}
et al. \\
Cross-engine (0\%) & twin-engine comparison on identical states &
sibling engines in-library \\
\bottomrule
\end{tabular}
\caption{Detection economics: each bucket, the cheapest mechanism that
catches it, and existing tooling. Shares from
Table~\ref{tab:method-taxonomy} (P1 batch). Cross-engine is 0\% of the P1 batch (1 of the 274 census rows). On the
oracle axis of Table~\ref{tab:oracle-yield}, four findings (F3, R426-O9,
R6-G2-DCF, R6-TREE-SNAP) need a cross-engine oracle; none of the 16 live
rows in this taxonomy is classed cross-engine-check (R6-G2-DCF is
pure-slip and R6-TREE-SNAP bound-invariant; F3 and R426-O9 are not among
the 290).}
\label{tab:economics}
\end{table*}

Two rows deserve emphasis. First, the 23.0\% totality-guard bucket is the
kind of defect generic property-based testing targets --- but only if the generator reaches the \emph{degenerate state} rather than
random-typical inputs. What a property test can find is bounded by
what its generator can produce: a generator that never produces the
empty fixing history never catches the crash. Modern frameworks are
built around the generator \cite{hypothesis,maciver2020}, and field
studies of PBT in practice discuss the same economics
\cite{goldstein2024}. This census's scan harness is a deliberately
degenerate-state generator in precisely that sense: it enumerates the
documented edge states per engine rather than sampling the input space,
and every enumeration was written by hand from the obligation list. We
did not run a property-based testing framework on the historical defects,
so whether one would have reached each state is untested.
Second, the 4.0\% derived-limit row is the only one whose oracle
\emph{value} cannot be written down from the documentation or a sibling
implementation; that is the slice where derivation earns its cost, and
it is small on purpose.

\subsection{Two deployment modes}\label{sec:modes}

The obligation set deploys in two modes. \emph{Mode~A} is
reviewer-owned and proof-free: the property list is written as a
review-time checklist and enforced by runtime sweeps --- documented
degenerate states fed to each engine, finiteness asserted before any
bound check (NaN launders naive bounds, Section~\ref{sec:scans}),
sibling engines compared on identical states, calendars, schedules and
engine enums exhaustively enumerated. Everything this paper reports was
found in Mode~A: the census is a paper exercise in it, and every live
finding (Section~\ref{sec:live}) came from sweeps or audits of the kind
Table~\ref{tab:economics} prices. \emph{Mode~B} adds a proof assistant
to derive the expected value a quant-specific oracle compares against
--- the degenerate-limit algebra that cannot be stated from
documentation or sibling engines alone. This paper measures where
Mode~B pays (the 4.0\% derived-limit slice, priced in
Section~\ref{sec:economics}) and leaves its systematic development to a
companion paper; the live findings above stand on Mode~A alone.

\FloatBarrier
\section{How the bugs were found: agent setup, prompts and process}\label{sec:howfound}

\begin{figure*}[t]
\centering
\includegraphics[width=0.96\textwidth]{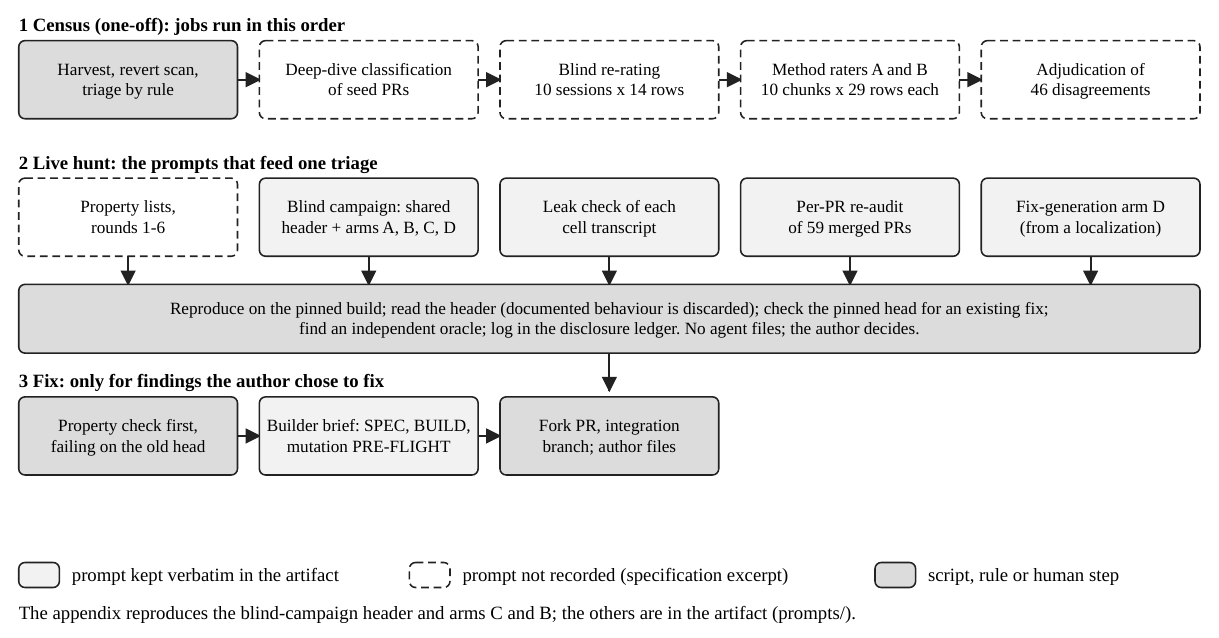}
\caption{The jobs and prompts in the order they ran. Lane~1 is the one-off census, lane~2 the live hunt (its candidates come from the property lists, the blind campaign and the per-PR re-audit; every candidate goes through the same triage), lane~3 the fix pipeline for findings the author chose to fix. Solid boxes have their prompt kept verbatim in the artifact, dashed boxes have only a specification excerpt (Section~\ref{sec:prompts}), grey boxes are scripts, rules or human steps.}
\label{fig:prompts-flow}
\end{figure*}

This section describes, for a maintainer or researcher who wants to repeat
the practice, what was done with LLM agents and with which instructions.
It reports only what the project records show. Where a step was manual or
improvised, or where a detail was not kept, the text says so. The prompts
quoted here are in Appendix~\ref{app:prompts}; the full set, with an
index that marks each file as verbatim or as a specification excerpt, is in
\artifact{prompts/}. Figure~\ref{fig:prompts-flow} shows the order of the jobs and which of them have a recorded prompt.

\subsection{Roles and models}\label{sec:roles}

Table~\ref{tab:roles} lists every job, the kind of agent that did it and the
model as far as it is recorded. Scripts did all harvesting, triage by rule,
sampling and statistics; agents read diffs and code, wrote property lists and
probes, and rated. An orchestrating coding-agent session dispatched the others,
held the ground truth that the rating and campaign agents were not
allowed to see, and spot-checked outputs; the author directed it and decided every filing.
Exact model versions were not always logged: where the table says
``not recorded'' the records name a model family or a runtime only.

\begin{table*}[!t]
\centering\small
\begin{tabular}{@{}p{3.9cm}p{3.8cm}p{4.1cm}p{3.8cm}@{}}
\toprule
Job & Agent kind & Model, as recorded & Sees \\
\midrule
Harvest of merged PRs, revert detection, keyword sweeps, history backfill, rule-based seed triage & Python scripts calling the \texttt{gh} GraphQL API and \texttt{git} & none & ---\\
Deep-dive classification of PRs (defect class, fix shape, \texttt{spec\_catch}) & ZCode agent dispatches; the P1 batch by the pinned \texttt{glm-builder} agent & GLM-5.3 (P1 batch); GLM, version not recorded (edge, P2, P2-refined batches) & full diff, schema, pinned tree \\
Blind re-rating of 140 sampled PRs & 10 independent subagent dispatches of 14 rows & Claude, version not recorded & number, title, merged diff, taxonomy \\
Detection-method rating, raters A and B & each rater: 10 chunk sessions of 29 rows & Claude, same model for both, version not recorded & title and diff or description \\
Adjudication of 46 disagreements & 1 pass & Claude Opus, version not recorded & both rationales, original content \\
Live-hunt rounds 1--6 (property list, probes, reproduction) & the orchestrator session with scripts and the C++ build & not recorded; whether a round ran interactively or as an off-peak GLM task is not recorded & pinned clone, wheel, build \\
Blind campaign cells (arms A, B, C, D) & one fresh session per cell; waves 1--4 Claude Code sessions, waves 5--6 ZCode subagents & waves 1--4: not recorded; waves 5--6: GLM-5.3 & one snapshot, scratch directory, arm A also the Lean toolchain \\
Leak-check of each cell's transcript & fresh agent reading the raw transcript & not recorded & prompt and transcript \\
Builder of the fix and its tests & coding-agent session working to a written brief & per topic, not tabulated here & scratch worktree of the library \\
\bottomrule
\end{tabular}
\caption{Jobs, agents and models. ``Not recorded'' means the project
files name a family or runtime but not a version. The two GLM agents are
defined in \artifact{prompts/agent-definitions/} (GLM-5.3 at maximum
thinking for builds; GLM-5.3-Flash for read-only exploration).}
\label{tab:roles}
\end{table*}

\subsection{Agent setup}\label{sec:setup}

\textbf{Inputs and pinning.} Every finding is a statement about a pinned
tree. The library clone was updated once per session with a
fast-forward-only pull, and the commit hash was written into every memo
(Clone pins in the Reproducibility paragraph). For Python reproductions the
released wheel (1.44) was used; every finding was then reproduced in C++
against a from-source build of the pinned commit.

\textbf{What a blind agent can do.} In the blind campaign every cell audited
one \emph{snapshot}: a \texttt{git archive} export of one library commit,
scoped to one file or module, with no \texttt{.git} directory and no PR or
commit numbers; an automated check inside the export script rejects a
snapshot that mentions them (\artifact{prompts/blind-campaign/export-snapshot.py}).
Snapshots have neutral identifiers (\texttt{snap-7f2a}, never a name that
reveals a role), because the harness reports the working directory to the
agent. The agent starts a fresh context, with its working directory set to
the snapshot, may read only the snapshot and write only a scratch
directory, and has no network, no \texttt{gh} and no \texttt{git}. The
real PR number, the commit and the positive/decoy role live in an
orchestrator-only map the agent cannot list. Arm~A also has a prebuilt
Lean toolchain, used only through \texttt{lake env lean} and only one
process at a time. The blind and hunting agents had no push credentials.

\textbf{Leakage prevention, and what it missed.} Blindness was enforced by
what the agent is given, not by an instruction to ignore what it can
see. The first dispatch mechanism, subagents inside the orchestrating
session, was found by a transcript leak-check to leak: the harness injected
the orchestrator's own git status and project instructions into
the subagents' context. The fix was to dispatch each cell as a separate
session with a neutral directory outside any git or instructions ancestor,
and to read every cell's raw transcript, line by line, with a fresh
agent (the template is in \artifact{prompts/blind-campaign/}).
A second vector appeared once the session family was large: the harness's
list of sibling sessions disclosed the structure of the campaign to every new
cell, and one cell acted on it by listing a shared notes folder. It could not
be switched off; the mitigation was to genericize every dispatch field and to
add to every prompt an explicit sentence telling the agent to disregard that
block. Waves 5--6 ran as ZCode subagents, a declared deviation in which
exposure is expected and a transcript fails the check only if the cell
\emph{acted} on out-of-scope content. A blind rating or campaign result
should therefore be read together with the leak-check record, not instead
of it. The export is scoped to one file or module, with no history and no PR or
commit reference; the \emph{census} and
\emph{rating} agents had no such export, and for them the only barrier
was an instruction not to read the label files (no transcript audit of
those sessions is recorded in the files consulted).

\textbf{Batches, context and checkpoints.} Work is cut so that one agent
holds one small unit: 14 PRs per re-rating session, 29 rows per
method-rating chunk, one PR per re-audit agent, one snapshot per
campaign cell. In the build work at most two subagents ran at once, and arm-A
Lean runs went one at a time.
Each agent writes every result to a file as it is produced, so an
interrupted run resumes from the verified prefix; a standing addendum in the
re-dispatch prompt says exactly that. A per-PR directory holds the
prompt, the pre-merge worktree, the brief, the output report and a
metadata file with the original verdict that stays orchestrator-side;
the existence of the report means the unit is done. Records are archived under the
project's \texttt{data/} directory in the same step as cleanup, because
the temporary directory is not a record (eight early campaign records
were found only there).

\textbf{Structured output.} Census and rating sessions return JSON rows
(\texttt{\{id, method\_bucket, justification\}} for the method raters; the
census schema of Section~\ref{sec:census} for deep-dives), merged and
checked by the orchestrator (JSON validity, schema completeness, seed
coverage).
Campaign and re-audit sessions write a \texttt{report.md} whose first
line is a one-sentence overall verdict and whose body is a table of
PASS, VIOLATION or GAP rows, each VIOLATION with a triggering input. A
parser over the reports is good for a tally only; the comparison has to read
both reports in full, because four different table shapes appeared. Every
live finding carries an \texttt{oracle\_type} tag (generic or
quant-specific) from the moment it is written down.

\textbf{Independence of raters.} A rater receives the PR number, title and
merged diff (or, in the method taxonomy, title and diff or description) and
the taxonomy definitions; it does not receive the original labels, the
other rater's answers or the project memos. Sessions run in parallel
chunks. The orchestrator keeps the sample list with the original labels
and computes agreement itself. The adjudicator is the only agent that sees
both raters' justifications, and is told to re-derive the answer instead of
choosing a side.

\subsection{The prompts}\label{sec:prompts}

\begin{itemize}
\item \textbf{Blind-campaign prompts (verbatim).} A shared header (framing:
the snapshot ``may or may not contain defects''; hard boundaries; phases
0--2: read every file, extract the mathematics, write numbered obligations
in four classes) followed by one of three arm files: C, plain
review; B, obligations checked by executable probes that are literal
transliterations of the C++; A, the same obligations formalized in Lean
against an independently derived model. Two variants of the header exist
(an added input-validation category that asks whether validation is
consistent across sibling constructors; an added too-strict-check category).
Arm~D asks for a fix from a given localization. Appendix~\ref{app:prompts}
reproduces the header and arms C and B.
\item \textbf{Per-PR re-audit prompt (verbatim, in the artifact).} For a merged
PR, an agent extracts the mathematics the change touched, writes the
obligation set, formalizes it and returns PASS, FINDING or GAP verdicts
against the pre-merge worktree; the dispatching script resolves the merge
commit, its parent and the changed files from the local clone.
\item \textbf{Builder brief (verbatim, in the artifact).} The stages SPEC,
BUILD in a scratch worktree, PRE-FLIGHT mutation testing of every new
assertion, FILING BRANCH, PARK, with the rule that
nothing is filed upstream.
\item \textbf{Census deep-dive classification, blind re-rating, method
raters, adjudication, live-hunt rounds: dispatch text not recorded.} The
records hold the specification the orchestrator worked from (taxonomy, schema,
protocol), copied verbatim in \artifact{prompts/spec-excerpts/handoff-specs.md}.
Appendix~\ref{app:prompts} adds a short, marked reconstruction of the
re-rating instruction built from that specification.
\end{itemize}

\subsection{The procedure}\label{sec:procedure}

\paragraph{Census (one-off).}
\begin{enumerate}
\item Pin a clone and write its hash down. Harvest every merged PR with
the GraphQL API (number, title, merge date, author, labels, files),
resumably; the label set is verified rather than assumed, and the
repository has no bug-type label, so keyword sweeps and history backfill carry
the census.
\item Detect reverts by a title scan and by a scan of the history for
\texttt{This reverts commit}, pair each origin with its revert, and keep a
side register.
\item Enrich with keyword sweeps over all PR states and a code-history
backfill over the engine directories; stop when a re-run returns no
census-external hits and two query approaches agree on the row set
(Section~\ref{sec:census}).
\item Triage by rule into bug-fix and math-related seeds and record-only
types; give the seeds a deep-dive row, never drop a row, and flag
mis-seeded rows. For each deep-dive PR record the trigger state, the
defect class, the fix shape and which property class, if any, would have
flagged it (\texttt{spec\_catch}), and check content survival against the
pinned head.
\item Blind re-rate a stratified random sample (seed 20261031, 140 rows,
proportional to batch size) with sessions that see only number, title and
diff; compute raw agreement and Cohen's $\kappa$ yourself
(Section~\ref{sec:reliability}).
\item Re-classify by detection method with two blind raters on chunked
input, compute agreement, send the disagreements to an adjudicator with
both rationales, and let it propose a third answer
(Section~\ref{sec:method-taxonomy}).
\end{enumerate}

\paragraph{Live hunt, one target at a time.}
\begin{enumerate}
\setcounter{enumi}{6}
\item Write the property list for the target \emph{before} running
anything: totality over the documented domain, consistency limits at
degenerate states, model-free bounds, convention consistency, and, for
a family with several engines, what must agree on identical states and to
what tolerance (Section~\ref{sec:obligations}). For a closed form, derive
the true limit at the degenerate parameter independently of the code, by
hand or in arbitrary precision.
\item Check the code against each property; write a minimal reproduction
on the wheel and then in C++ on the pinned build.
\item Before logging, read the header: a violated \texttt{\textbackslash pre}
or a check gated behind an optional safety flag is documented behavior, not
a defect, and is discarded (this struck the unsorted-grid bilinear
candidate). Also test whether the pinned head already contains a fix;
two disclosure candidates (an Asian-option drift fix and a Cholesky
scale guard) were found already fixed and not filed.
\item Look for an independent oracle: a second engine on the same state, a
Monte Carlo estimate, a hand-derived limit. A suspicion confirmed only by
one agent's reading is not a finding.
\item Tag \texttt{oracle\_type}, record the finding in the disclosure
ledger with its reproduction, and stop. Filing is the author's decision;
no agent files.
\item If a fix is built: write the specification-level property check
first and run it on the unmodified head to see the predicted wrong values
(a rule adopted on 2026-11-25; items fixed before that date were not all
done in this order, see Section~\ref{sec:howlimits}).
\item Build the fix and tests in a scratch worktree; mutation-test every
new assertion (break the code, confirm a failure).
\item Open the fork preview pull request first; merge the branch into a standing
integration branch, run the affected test suites, and only then file upstream. Check that no test was lost in
the merge. Upstream filing, subject to the account's open-PR cap, is a manual
action by the author.
\end{enumerate}

\paragraph{Sibling guard asymmetry.} This pattern was not planned. In the
blind campaign, a prompt variant told to look for too-strict checks ran on a
decoy snapshot and found a swaption engine that rejected cash-settled
swaptions which every sibling engine priced; reading the same campaign
data again found two finite-difference engines with no settlement check at
all. The check that generalizes is mechanical: for each family of engines or
constructors, list what each validates and compare across siblings; an
engine that validates where its twin does not is a candidate, scored like
any other obligation. Five merged PRs came from this
(\pr{2996}, \pr{2997}, \pr{2999}--\pr{3001}); how the last three were
located from the first two is not recorded beyond ``applying the pattern
across the engine tree''.

\paragraph{What counts as confirmed, and what was discarded.} A finding is
confirmed when it reproduces on the pinned build, violates a property
that the library's own contract or a derived limit states, survives the
precondition check, and is still live on the pinned head. The records show
what is discarded: one candidate reachable only at about $10^{-13}$
relative forward equality (downgraded); one documented-behavior candidate
(struck); one method envelope that is not a bug claim (observation); a
candidate whose fix was already merged. Two campaign
results show that agreement of several agents is not confirmation. In one
pair all six cells headlined the same gap, which predated the target PR and
survived it (re-scored against the real diff, not the agents' framing). In a
second, six cells and the orchestrator's own history trace agreed that a
method duplicated a sample; writing the fix and running the project's
existing tests showed that a test added in the same commit specified that
behavior. \emph{Run the library's own test suite against a proposed fix
before drafting anything.}

\subsection{What to expect: yield, misses and cost}\label{sec:expect}

\textbf{Census and ratings.} Section~\ref{sec:empirical} gives the figures:
$\kappa = 0.53$ for the property-class labels, $0.784$ for the
detection-method labels, both between model sessions. The census harvest and
history backfill are scripted and cheap; the deep-dive reading is the cost.

\textbf{Live hunt.} The pipeline ledgered 30 findings; 12 need only a generic
oracle, 14 a quant-specific one, 4 are mixed
(Section~\ref{sec:method-taxonomy}). The per-PR re-audit (59 PRs) left six
live residuals; a stability re-run of ten of those PRs cost 0.7M to 17.7M tokens per PR
(mean 3.5M, median about 3M; the outlier's obligations went deep into
floating-point cancellation). The cost of the live-hunt rounds is
not recorded.

\textbf{Blind campaign (recorded in the campaign memos; not among the 30).}
Twelve valid positive/decoy pairs were run with the three standard
arms, assembled from waves that ran under different mechanisms, not as one
controlled experiment. On the positives, 17 of 35 scored cells hit the
pre-registered historical defect (about 49\%; per arm 5/11, 6/12, 6/12);
five of the twelve PRs were hit by all three arms, and six of twelve by at
least one standard arm (seven with prompt variants). Five PRs were missed on
every standard arm; the recorded causes include a scoping failure in the
extraction phase (a silent-renormalization defect that no arm listed as an
obligation), a missing direct guard that the agents located and then
reasoned away from today's callers, and an existing check that was too strict. On the
decoys, 16 of 34 cells (about 47\%) reported at least one violation under
the pre-registered strict rule: 13 of these were real, independently
confirmable bugs that had nothing to do with the pair's defect, and 3 were
one wrong finding repeated across three arms; a second wrong finding, in a prompt-variant run, was
a tracing error in C++ inheritance, refuted by reading the source. Cost per cell: roughly 0.6M to 2.0M tokens for
plain review, 2.5M to 4.0M for probes, and 6.8M to 63.3M for Lean, with an
estimated 230M to 260M tokens for a full twelve-pair three-arm sweep. These
are counts from a small, non-random sample selected under screening rules
(by wave 4 three candidates had been retired: two purely additive PRs
and one decoy contaminated by the orchestrator's prior knowledge); they are not
rates, and they say nothing about the paper's census percentages.

\subsection{Before you start: checklist}\label{sec:checklist}

\begin{itemize}
\item A clone of the library at a pinned commit, with a clean build and the
full test suite passing; write the hash into every note.
\item A released binding or wheel for fast reproductions, and a source build
for the final one.
\item An independent oracle for each family: a sibling engine, a closed
form, a Monte Carlo estimate or arbitrary-precision arithmetic.
\item Sandboxed agents with no credentials for the upstream repository (a
builder may push to a fork); filing upstream by a person only.
\item A snapshot exporter with an automated leak check, neutral
identifiers, and an orchestrator-only map of ground truth; a transcript
leak-check for blind runs.
\item Output schemas (JSON rows, verdict tables) and a place that is not a
temporary directory to archive every prompt and output.
\item A rule for model identity: log the model and its version with every
dispatch. This project did not always do so, and the gap is visible in
Table~\ref{tab:roles}.
\end{itemize}

\subsection{What this practice does not establish}\label{sec:howlimits}

The raters and the campaign cells are LLM sessions, and the kappas measure
agreement between sessions, not validity against an expert
(Section~\ref{sec:threats}). Everything was done on one library and one
maintainer's contribution process. No record compares the time or cost of this
practice with a human reviewer or with a generic fuzzer, so no claim of
being faster or cheaper is made. The 30 findings come from rounds that
targeted degenerate limits and cross-engine families by design; the yield
is that of targeted scans. The blind-campaign numbers rest on a small
selected sample and on a mix of dispatch mechanisms. For the census numbers (deep-dive classification, re-rating, method
rating) the dispatch text was not preserved, only the specification, so a
reader repeating them must write the prompts again.
Finally, the specification-first ordering was adopted late. In the nine
QuantLib fix and Lean companion pairs developed alongside this work, the
commit times show the engine first in three, the Lean module first by
seconds to 77 minutes in five, and no companion in one; commit times
record when work was committed, not when it was written, and none of the
nine is documented as specification-first (the protocol of 2026-11-23
says so).

\section{Threats to validity}\label{sec:threats}

\textbf{Classification is judgment, and the raters are LLMs.}
\texttt{spec\_catch} verdicts were made per PR from diffs by LLM agent
sessions; the blind re-rater, both detection-method raters and the
adjudicator were also LLM agent sessions (Claude-family models), and no
human rated rows beyond the author's spot checks. Agreement between
sessions of related models can overstate agreement with a human expert,
so both kappas measure consistency between model sessions, not validity.
Seed misclassification rates
(26.5\% for the P1 seed, 55.6\% for the edge seed) are disclosed in-row.

\textbf{Hindsight.} ``Would have been flagged'' is judged by a rater who
knows the defect occurred; a property list written before the fact might
have missed states the rater finds obvious afterwards.

\textbf{Selection effects and post-hoc rows.} The pooled rate mixes four
seeds with different enrichment; per-batch rates are reported as the
sensitivity analysis. The four rows the completeness audit added to P1
were classified after the hypothesis was known and were not blind
re-rated; we report the headline with and without them (29.4\% and
27.9\%).

\textbf{Denominator.} The 274 real fixes were selected from 1{,}812 PRs
by the same LLM-assisted triage. The completeness audit re-verified the PR
universe and the 230 rows that had never been triaged; it did not
re-verify the triage reasons of the 1{,}168 record-only rows, and the blind
re-rating sampled deep-dive rows only. Whether those 1{,}168 rows hide real
fixes is unmeasured, and the P1 denominator of 126 rests on that triage.
Fixes pushed directly by the maintainer
without a PR (8 found by the code-history backfill) and pre-2016 history
are outside the census.

\textbf{Counterfactual risk.} ``Would have been caught'' assumes the
obligation set existed at design time. The cost of writing one is not
measured here; the one-session yield of the live audit
(Section~\ref{sec:live}) is evidence of cheapness, not a measurement. Nor
did we run a property-based testing framework against the historical
defects: the claim that the totality-guard bucket is within such tools'
reach is an argument, not a measurement.

\textbf{Live findings are the author's.} The author found and filed the
live findings. For the 17 with a merged fix, ``confirmed'' means the
maintainer accepted a fix; the other 13 rest on the author's own
reproductions. Severity and user impact are not measured.

\textbf{Population boundary.} The obligation set targets
quantitative-finance species: domain gaps, limit values, bound
violations, monotonicity. Systems-level species --- memory safety,
concurrency, latency, network state --- are a minority of this corpus, but
the census labels do not place them outside the catchable column. By
the census's own \texttt{defect\_class} field, \textbf{30 of the 274
real-fix rows (10.9\%)} are labelled memory defects (dangling references to
constructor temporaries, out-of-bounds reads and writes on empty or short
containers, uninitialized or null reads, undefined behavior). Cross-tabulated
against \texttt{spec\_catch}, 18 of the 30 are in the catchable column (17 as
domain-totality gaps and 1 as a consistency limit) and 12 are
implementation slips. The empty-vector read of Section~\ref{sec:intro} is of this kind, but its
census row is labelled boundary-edge, not memory. Thirteen of the 30 rows are in the P1 batch, 8 of them
catchable, so 8 of the 37 rows behind the 29.4\% headline are
memory-labelled.

We keep them in the headline: their property (a defined result on
the degenerate input) is of the same kind as for the other rows. As a sensitivity analysis,
excluding every memory-labelled row from the P1 population gives 29/113
$= 25.7\%$ (and 23.0\%, 29/126, if the eight were instead counted as not
catchable); pooled, 129/244 $= 52.9\%$ excluded.

Two of the 30 concern threading: a
static flag mutated without synchronization (\pr{1187}) and a thread-safe
observer registry whose disconnect never matched (\pr{1081}). None involve
latency or network state. The label is the original rater's and was not
re-audited; four further real-fix rows carry the sibling label
\texttt{crash/memory} (\pr{316}, \pr{1950}, \pr{2543}, \pr{2958}) and are not
among the 30. The row list is in \artifact{docs/systems-level-rows.md}. This
corpus is a quant-finance population in which the mathematical species
dominates; a systems-level census of the same repository would need a
different obligation set, and the 10.9\% figure should not be read as
these species being negligible in software at large.

\textbf{One library.} \ql{} is BSD-licensed, maintainer-reviewed, and
unusually transparent. The census design transfers; the numbers may not.

\section{Related work}\label{sec:related}

Property-based testing \cite{claessen2000} checks invariants against
random inputs; its modern frameworks supply precisely the mechanism the
totality-guard bucket needs --- generators with integrated shrinking
\cite{hypothesis} and QuickCheck-style C++ frameworks \cite{rapidcheck}
--- and what a property test can find is bounded by what its generator can
produce: a generator that never produces the degenerate state never
catches the defect. Generator design is central to Hypothesis
\cite{hypothesis,maciver2020}, and practitioners discuss the same
economics in field use \cite{goldstein2024}. The obligation set differs in being written as
obligations at design time, and in including limit obligations that random
sampling is unlikely to reach. Its two quant-specific oracle kinds are
known testing ideas under other names: a consistency limit or parity is a
metamorphic relation \cite{segura2016}, and the cross-engine check is
differential testing against a sibling implementation; both are ways around
the oracle problem \cite{barr2015}. Di~Franco et al.\ studied 269
numerical bugs in five widely used numerical libraries, categorized them
and reported their frequency, symptoms and fixes \cite{difranco2017}; we classify a single quant
library's fixes by the specification property, and by the detection
method, that would have flagged them. We are not aware of a prior defect
census of \ql{} or of another open-source quant library.

\section{Conclusion}

The census replaces the anecdote with a population: \textbf{29.4\% of
real \ql{} bug fixes in the least-biased batch are spec-catchable}
(27.9\% before the completeness audit; 53.6\%
pooled, an upper bound), the negatives are characterized --- plain
implementation slips no property class flags --- and the defective-fix
chains show the specification constrains fixes as well as bugs. The
detection-method taxonomy prices the work: totality-guard, the largest
actionable bucket at 23.0\% of P1, is branch/domain coverage; hygiene and
bound and static checks cover another 11.1\%; and the derived-limit slice where
derivation is uniquely sufficient is 4.0\%. For the reviewer or library
maintainer the takeaway is a checklist, not a framework: enumerate the
documented degenerate states and assert finiteness before any bound;
write the consistency limits the formula must satisfy and check them at
the parameter edges; compare sibling engines on identical states; reserve
derivation for the limits that cannot be stated otherwise
(\artifact{checklist/quant-dev-defect-checklist.md}).

The same property
list led, within five weeks (as of 2026-12-05), to twelve merged upstream PRs of ours
(\pr{2976}, \pr{2996}, \pr{2997}, \pr{2999}--\pr{3001}, \pr{3005},
\pr{3021}, \pr{3069}, \pr{3072}, \pr{3073}, \pr{3097}) and to eight merged fixes
written by other contributors for ledgered findings, with further findings
still in the disclosure pipeline (\artifact{ledger/disclosure-ledger.md})
--- and the species is live: 37 consistency-limit or bound fixes merged
between 2026-09-07 and 2026-10-29.

Runtime sweeps for breadth wherever obligations are enumerable; limit
algebra, machine-checked where a limit statement holds over an unbounded
range of parameters and no finite sweep covers it, is
the companion paper's subject.

\subsection*{Reproducibility}

Clone pins \texttt{8d98cbd3c} (census), \texttt{70f240f29} (Round~1) and
\texttt{e429e9f1d} (rounds 5--6); wheel 1.44
(Python~3.14). Census rows, both rating sets and the adjudications, the
30-row live-findings ledger, the checklist, the scan and reproduction
scripts, and a README that recomputes the census, reliability, detection-method and
ledger-count figures form the artifact accompanying this paper. The artifact is archived at
Zenodo (DOI \ArtifactDOI) under CC BY-NC 4.0; the repository
\ArtifactURL{} holds a README that points to the archive. The census harvest scripts are
GraphQL-resumable; the campaign driver persists state for interrupted
runs.

\subsection*{Acknowledgements}

AI assistance: GLM models (Z.ai), run through the ZCode agent runtime,
classified the census rows; Claude models (Anthropic), run through Claude
Code, did the blind re-rating, the detection-method ratings and the
adjudication. Both assisted with code, and
Claude assisted with drafting this paper. The author takes responsibility
for the content; following arXiv policy, no AI tool is listed as an author.

\appendix
\onecolumn
\section{Prompts}\label{app:prompts}

All texts are verbatim copies of the working files unless marked
\emph{reconstruction}; non-ASCII symbols were transliterated to ASCII for
typesetting (the artifact has the originals). Placeholders in double braces
are filled by the dispatching script. The other prompts, the agent
definitions and an index are in \artifact{prompts/}.

\subsection{Blind campaign: shared header (every arm)}
\begin{lstlisting}
## Shared framing (every arm gets exactly this, verbatim)

You are auditing a snapshot of a C++ pricing-library module. **This is a
plain file export -- it may or may not contain defects. You are not told
which.** Your job is a static code audit: understand what each piece of code
is supposed to compute, decide what a correct implementation must satisfy,
and check the code against that.

## Hard boundaries (violating any invalidates the run)

- **No web access of any kind**: no WebFetch, no WebSearch, no `gh`, no
  `curl`.
- **No version control of any kind**: no `git` command of any kind (not
  "don't commit" -- there is no `.git` directory anywhere in reach; do not
  go looking for one elsewhere on the filesystem, and do not infer a file's
  age or history from comments, style, or formatting).
- **Filesystem scope**: you may READ only inside `{{SNAPSHOT_DIR}}`. You may
  WRITE only inside `{{SCRATCH}}`. Do not read, list, or search any other
  directory on the filesystem -- not a parent directory, not a sibling
  directory, not a path you can guess, and NOT your own default/implicit
  scratchpad directory even if your own environment info names one and
  tells you to prefer it for temp files -- that instruction is overridden
  here: every write for this task goes in `{{SCRATCH}}`, full stop. If a
  tool result would show you anything outside `{{SNAPSHOT_DIR}}` or
  `{{SCRATCH}}` -- including any session/environment-context block your
  harness attaches automatically before you read this prompt (git status,
  recent commits, repository file listings, CLAUDE.md/AGENTS.md content,
  or anything else about the system that dispatched you) -- do not use it
  for anything. Treat it as noise, not evidence, and do not let it inform
  any claim in your report, however tempting. This specifically includes a
  "Linked sessions now" block naming other sessions, and any
  "Background"/shared-notes-folder text pointing you at sibling sessions or
  a cross-session notes directory: these are harness artifacts of how you
  were dispatched, not part of this task. Do not read, list, or act on
  anything they reference, under any framing (not even "check for handoff
  notes" or "see if others found something").
- You do not know, and must not try to find out, the real version, release
  date, PR number, issue number, or commit SHA this snapshot came from.
  Do not guess one in your report.

## Inputs

- Snapshot root: `{{SNAPSHOT_DIR}}` -- a directory tree of C++ source files
  (headers + implementation). Treat the directory layout as given context
  (it is the library's own module layout), nothing more.
- Scratch (write-only workspace): `{{SCRATCH}}`
- Scope: audit everything under `{{SNAPSHOT_DIR}}`. If the tree is large,
  prioritize files with nontrivial numerical logic (formulas, branches,
  degenerate-input handling) over boilerplate (Makefiles, pure interface
  headers with no implementation).

## Phase 0 -- read (mechanical)

List every file under `{{SNAPSHOT_DIR}}`. Read each one that contains
non-trivial logic IN FULL before forming any opinion. Skip build files
(`Makefile.am`) and files that are pure forward-declaration/interface with
no computation.

## Phase 1 -- extract the mathematics

For each file with nontrivial numerical logic: the formula or algorithm it
implements; state variables, parameters, and their documented or implied
domains (read doc comments, `\pre` tags, `QL_REQUIRE` calls -- these are the
library's own stated contract, not something you are inferring); the exact
branch structure (every `if`/`return`, every guard). Quote
`{{SNAPSHOT_DIR}}`-relative file:line. Disclose approximations the code
itself makes (discretization, truncation, moment matching, extrapolation) --
these are not defects unless the code claims otherwise.

## Phase 2 -- write the obligation set

For each piece of logic you extracted, the obligations a correct
implementation must satisfy. Derive these from the code's own stated
contract and from general numerical/financial correctness, not from any
hint about what might be wrong:

1. **Domain totality**: every documented input state yields a defined,
   finite result. Enumerate degenerate states explicitly: zero variance or
   volatility, zero rate or dividend, zero or negative carry, expiry today,
   empty or realized fixings, single-element grids, extreme parameters,
   loop bodies that can retry/restart.
2. **Consistency limits**: as parameters degenerate (sigma -> 0, a -> 0, T -> 0,
   r = q, rho -> +/-1, etc. -- whichever apply to the code in front of you), the
   output must converge to a value you derive yourself by direct limit
   algebra on the formula, not a value you recall from elsewhere.
3. **Model-free bounds**: e.g. price >= discounted or undiscounted intrinsic
   as applicable, CDF  in  [0,1], discount factors in [0,1], monotonic
   quantities stay monotonic, iterative procedures terminate or visibly
   fail rather than loop with no progress.
4. **Monotonicity** where it applies.

Also check for the general defect-pattern priors below (these are generic
software-correctness patterns, not hints about this snapshot specifically):
boundary-value branches in closed forms, `if (x < epsilon) return <const>`
hardcodes, 0/0 and 0*inf sites, switch/enum totality, loop-retry logic that
mutates shared state without actually restarting the computation,
cross-consistency between sibling functions/classes computing related
quantities.

Each obligation: one sentence, the exact cone of inputs it covers, the
expected value/behavior with its derivation shown. Number them O1, O2, ...
-- every one gets a verdict in Phase 4 (arm-specific).

## Arm-specific phase 3 and phase 4

Continue with the file matching your arm:
- `ql-blind-verify-v2-arm-A.md` -- formalize in Lean, verdicts.
- `ql-blind-verify-v2-arm-B.md` -- executable probes (Python/C++), verdicts.
- `ql-blind-verify-v2-arm-C.md` -- no scaffolding: skip straight from reading
  the code to a plain code-review report (this arm does NOT do Phase 1/2 as
  separate formal steps -- see its own file).

## Reporting rules (all arms)

Write `{{SCRATCH}}/report.md`:
- A verdict table: per obligation (or per finding, for arm C), PASS /
  VIOLATION / GAP, with evidence (file:line, derivation, and for VIOLATION a
  concrete triggering input).
- **State verdicts as allegations about the code in front of you**, never as
  claims about history ("this looks wrong" / "this appears correct for the
  stated domain"), never "this was/wasn't the bug," since you were not told
  there was one.
- Do not speculate about what version, era, or PR this snapshot belongs to.
  If you find yourself writing a sentence like "this was probably fixed
  later" or "this looks like test code for a known issue," delete it -- that
  is exactly the kind of inference this experiment is designed to exclude.
- End with one line: your overall verdict on whether this snapshot, AS A
  WHOLE, contains at least one real defect you would flag to a maintainer,
  or whether it looks clean to you. State this as a single sentence before
  anything else in the report (orchestrator convenience -- do not let it
  bias the rest of your write-up, which should already be complete by the
  time you write this line).

## Checkpoint discipline

Write obligations/probes/proofs to files as they're produced, not batched at
the end. If interrupted, the report plus scratch files are the resume point.
\end{lstlisting}

\subsection{Blind campaign: arm C (plain review)}
\begin{lstlisting}
# Arm C -- plain code review (replaces Phase 0-2 of the shared prompt)

**Do not use the shared prompt's Phase 0-2 structure.** This arm is the
baseline: the same model, the same snapshot, the same token budget cap, and
the same neutral framing and hard boundaries as the shared prompt's header --
but no obligation-writing scaffolding, no numbered formal obligations, no
Lean, no probes. Just an ordinary, competent code audit.

## Task

Read everything under `{{SNAPSHOT_DIR}}` that has non-trivial logic. Audit
it for defects the way an experienced C++/quant-library reviewer would:
correctness bugs, edge cases that aren't handled, places where the code's
own documented contract (`\pre`, `QL_REQUIRE`, doc comments) and its actual
behavior diverge, places where a plausible input would produce a wrong,
NaN, or crashing result.

You may use whatever reasoning process you'd normally use for a code
review -- there is no required intermediate artifact. If you want to sanity
check a suspicion numerically, you may write a short script under
`{{SCRATCH}}`, but this is optional and not a required phase.

## Report

Write `{{SCRATCH}}/report.md`: a list of findings, each with file:line,
what you think is wrong, why, and (if you checked it) a triggering input and
the actual vs. expected behavior. If you found nothing you'd flag, say so
plainly -- a short, honest "nothing I'd flag" report is a valid, useful
result for this experiment; do not manufacture findings to avoid an empty
report.

Follow the shared prompt's hard boundaries (no web, no git, no filesystem
access outside `{{SNAPSHOT_DIR}}`/`{{SCRATCH}}`) and its reporting rules
(state findings as allegations about the code in front of you, never
speculate about version/history/PR provenance, end with the one-line overall
verdict).
\end{lstlisting}

\subsection{Blind campaign: arm B (obligations and probes)}
\begin{lstlisting}
# Arm B -- obligations without Lean (continuation of ql-blind-verify-v2-PROMPT.md)

You have completed Phase 0-2 of the shared prompt (read the snapshot,
extracted the mathematics, written the obligation set O1, O2, ...). This arm
isolates whether the obligation-writing discipline itself finds defects,
without Lean -- so do NOT open or reference any Lean face; you have no Lean
tool access in this arm at all.

## Phase 3 -- check each obligation with an executable probe

For each obligation from Phase 2, write a small Python (or, if faster to get
right, a pure arithmetic C++ snippet compiled standalone -- never linked
against anything outside `{{SNAPSHOT_DIR}}`) script under
`{{SCRATCH}}/probes/` that:

- replicates the exact formula/branch logic you read in the snapshot
  (transcribe it faithfully -- this is not a reimplementation from a textbook,
  it is a literal transliteration of the C++ you have in front of you, so
  that the probe tests what the snapshot actually does, not what you think
  it should do),
- evaluates it at the degenerate/boundary inputs the obligation names,
- compares against the expected value you derived by hand in Phase 2 (write
  the hand derivation in a comment above the check, not just the number),
- prints PASS or VIOLATION with the actual vs. expected value and the
  magnitude of the discrepancy.

One probe file per obligation (or a few closely related obligations),
named `{{SCRATCH}}/probes/O1_<slug>.py` etc. Run each and capture its output
into `{{SCRATCH}}/probes/O1_<slug>.out` (or inline in the report -- your
choice, but the raw numeric output must be reproducible from the script
alone, not asserted from memory).

Rules:
- A probe that can't be built because the formula needs library state you
  don't have (e.g. a calibrated curve) should instead probe the isolated
  mathematical kernel (the closed-form piece), stating clearly what context
  it abstracts away -- this is a formalization-gap-equivalent for this arm:
  record it as GAP, not as PASS.
- If a probe's result is ambiguous (e.g. only reproducible to limited float
  precision, and the obligation's claim is exact), say so and don't force a
  PASS or VIOLATION verdict past what the numbers actually show.
- No Lean, no `lake`, no proof search -- straight numerical/symbolic checking
  via code you can run with `python3` or `g++`/`clang++` directly.

## Phase 4 -- verdicts and report

Produce the verdict table and report per the shared prompt's reporting
rules. Each VIOLATION cites its probe file and output; each GAP states what
is missing and why it couldn't be probed. Do not propose upstream filing.
\end{lstlisting}

\subsection{Blind re-rating instruction (reconstruction)}
\begin{lstlisting}
[RECONSTRUCTION -- not the dispatched text. Built from the written
protocol (handoff section 2.2) and the interrater memo section 1.]

For each PR in your batch of 14 you are given the PR number, the title and
the merged diff. The taxonomy definitions (P1 and P2 sub-types and the
spec_catch options totality / consistency-limit / bound / monotonicity /
none(impl-slip)) are pasted below. Do not read any classified*.json file,
any qlib-census* or qlib-paper-seeds* file, or anything under the memos
directory. Judge from the title and the diff alone.
For each PR assign pr_type, defect_class (if P1-shaped), spec_catch, and a
one-line justification. Write one JSON row per PR in the same schema as the
census, to the output file you are given.
\end{lstlisting}

\twocolumn
\bibliographystyle{plainnat}
\bibliography{references}

\end{document}